\documentclass[prd,amsmath,amssymb,superscriptaddress,preprintnumbers,twocolumn,nofootinbib,floatfix,10pt]{revtex4-1}
\usepackage{graphicx}
\usepackage{dcolumn}
\usepackage{bm}
\usepackage{amssymb}
\usepackage{latexsym}
\usepackage{booktabs}
\usepackage{amsmath}
\usepackage{multirow}
\usepackage{url}
\usepackage{footnote}
\usepackage{float}
\usepackage{threeparttable}
\usepackage[colorlinks=true, linkcolor=blue, citecolor=blue]{hyperref}
\usepackage[bottom]{footmisc}

\usepackage[normalem]{ulem}
\usepackage{color}
\usepackage{array}
\usepackage{enumerate}
\usepackage{adjustbox}

\usepackage{makecell}
\usepackage{diagbox}
\usepackage{epstopdf}
\usepackage{epsfig}
\usepackage{longtable}
\usepackage{supertabular}
\usepackage{algorithm}
\usepackage{pifont}
\usepackage{algorithmic}
\usepackage{changepage}
\usepackage{setspace}
\begin{document}

\title{Massive neutrinos meet emergent dark energy in light of DESI DR2}


\author{Yi-Min Zhang}\email{zhangyimin@stumail.neu.edu.cn} 
\affiliation{Liaoning Key Laboratory of Cosmology and Astrophysics, College of Sciences, Northeastern University, Shenyang 110819, China}

\author{Tian-Nuo Li}\thanks{Corresponding author}\email{litiannuo@ucas.ac.cn}
\affiliation{School of Fundamental Physics and Mathematical Sciences, Hangzhou Institute for Advanced Study, UCAS, Hangzhou 310024, China}
\affiliation{Liaoning Key Laboratory of Cosmology and Astrophysics, College of Sciences, Northeastern University, Shenyang 110819, China}

\author{Guo-Hong Du}\email{duguohong@stumail.neu.edu.cn} 
\affiliation{Liaoning Key Laboratory of Cosmology and Astrophysics, College of Sciences, Northeastern University, Shenyang 110819, China}

\author{Tonghua Liu}\email{liutongh@yangtzeu.edu.cn}
\affiliation{School of Physics and Optoelectronic Engineering, Yangtze University, Jingzhou 434023, China}

\author{Xiaolei Li}\email{lixiaolei@hebtu.edu.cn}
\affiliation{School of Physics, Hebei Normal University, Shijiazhuang 050024, China}

\author{\\Jing-Fei Zhang}\email{jfzhang@mail.neu.edu.cn}
\affiliation{Liaoning Key Laboratory of Cosmology and Astrophysics, College of Sciences, Northeastern University, Shenyang 110819, China}

\author{Xin Zhang}\thanks{Corresponding author}\email{zhangxin@mail.neu.edu.cn}   
\affiliation{Liaoning Key Laboratory of Cosmology and Astrophysics, College of Sciences, Northeastern University, Shenyang 110819, China}
\affiliation{MOE Key Laboratory of Data Analytics and Optimization for Smart Industry, Northeastern University, Shenyang 110819, China}
\affiliation{National Frontiers Science Center for Industrial Intelligence and Systems Optimization, Northeastern University, Shenyang 110819, China}

\begin{abstract}
\noindent Recent baryon acoustic oscillation (BAO) measurements from DESI have brought new opportunities and challenges to the study of the nature of dark energy and neutrino masses. In this work, we investigate the impact of emergent dark energy models on cosmological neutrino mass constraints. By combining cosmic microwave background (CMB), DESI DR2 BAO, and supernova data, we find that the metastable emergent dark energy (MEDE) and $w_0w_a$CDM models yield very similar neutrino mass constraints owing to their similar dark energy equation-of-state evolution. For the CMB+DESI+DES-Dovekie data, the MEDE model yields an upper limit of $\sum m_\nu<0.131\,\mathrm{eV}$, relaxing the corresponding limit of $0.073\,\mathrm{eV}$ in $\Lambda$CDM by approximately 79\%. Interestingly, the phenomenologically emergent dark energy (PEDE) model yields $\sum m_\nu=0.142\pm0.047\,\mathrm{eV}$, together with a higher Hubble constant of $H_0=71.01\pm0.41\,\mathrm{km\,s^{-1}\,Mpc^{-1}}$, owing to its persistent phantom behavior. We also find that the MEDE model is statistically favored over the $\Lambda$CDM model and performs comparably to the $w_0w_a$CDM model, whereas the PEDE model provides a substantially worse fit to the observational data. Our study demonstrates that cosmological neutrino mass constraints depend on the evolution of dark energy and highlights the importance of accounting for the consistency of dark energy models with observational data when constraining neutrino masses.\looseness=-1
\end{abstract}
\maketitle

\section{Introduction}

Neutrino oscillation experiments have established that at least two neutrino mass eigenstates have nonzero masses and have measured the neutrino mass-squared differences~\cite{Super-Kamiokande:1998kpq,SNO:2002tuh}. However, oscillation experiments alone cannot determine the absolute neutrino mass scale, and the neutrino mass ordering remains unresolved~\cite{Esteban:2024eli,JUNO:2026tap}. Constraining the sum of neutrino masses, $\sum m_\nu$, is therefore an important topic in both particle physics and cosmology. Cosmological observations provide an independent and sensitive probe of the total neutrino mass~\cite{Lesgourgues:2006nd}. In the early universe, neutrinos are relativistic and contribute to the radiation energy density, thereby affecting the expansion history of the universe. As the universe expands, massive neutrinos gradually become nonrelativistic and contribute to the matter energy density. Meanwhile, neutrino free streaming suppresses the growth of matter perturbations on small scales. These effects make observations of the cosmic microwave background (CMB) and large-scale structure sensitive to neutrino masses~\cite{Zhang:2014dxk,Zhang:2014nta,Abazajian_2015-neuCMB,Coulton_2019-neuCMB,Zhang:2019ipd-21cmneu,Tanseri:2022zfe}. Within the $\Lambda$CDM framework, the combination of Planck 2018 CMB data and baryon acoustic oscillation (BAO) measurements yields an upper limit of $\sum m_\nu<0.12\,\mathrm{eV}$ at the 95\% confidence level (CL)~\cite{Planck:2018vyg}, demonstrating the power of cosmological observations in constraining the total neutrino mass at the sub-eV scale.

Cosmological constraints on neutrino masses depend on the underlying cosmological model, particularly on the nature of dark energy (DE)~\cite{Zhang:2015uhk,Zhao:2016ecj,Zhang:2017rbg,Yang:2017amu,RoyChoudhury:2018gay,Vagnozzi:2018jhn,Guo:2018gyo,Li:2020gtk,Yang:2020ope,Reeves:2022aoi,Zhang:2020mox,diValentino:2022njd,Feng:2021ipq}. Previous studies have revealed significant parameter degeneracies between the total neutrino mass and the DE equation-of-state (EoS) parameters, with different DE evolution histories leading to different neutrino mass constraints~\cite{Zhang:2015uhk,Zhao:2016ecj,Zhang:2017rbg}. Specifically, DE that always resides in the phantom regime ($w<-1$), or exhibits a ``quintom'' evolution from $w<-1$ at early times to $w>-1$ at late times, generally leads to looser upper limits on $\sum m_\nu$ than those obtained in the $\Lambda$CDM model~\cite{Zhang:2015uhk,Zhang:2017rbg}. The opposite EoS behavior generally leads to tighter constraints. These results highlight the important role of DE evolution in the cosmological inference of neutrino masses.

The recent BAO measurements from the DE Spectroscopic Instrument (DESI) have brought new opportunities and challenges to cosmological studies of neutrino masses. Within the $\Lambda$CDM model, the combination of DESI DR2 BAO and CMB data yields an upper limit of $\sum m_\nu<0.064\,\mathrm{eV}$~\cite{DESI:2025zgx}, approaching the lower bound of approximately $0.06\,\mathrm{eV}$ inferred from neutrino oscillation data for the normal ordering. However, the DESI results challenge the $\Lambda$CDM model picture by favoring a quintom evolution of DE from $w<-1$ at early times to $w>-1$ at late times within the $w_0w_a$CDM model~\cite{DESI:2025zgx}.\footnote{This finding has stimulated extensive investigations into the nature of DE and its implications for other aspects of cosmology~\cite{Gialamas:2024lyw,Wang:2024dka,Ye:2024ywg,Liu:2024yib,Li:2024qso,Giare:2024gpk,Reboucas:2024smm,Park:2024pew,Jiang:2024xnu,Yang:2024kdo,Li:2025vuh,Wolf:2025jed,Shajib:2025tpd,Chaussidon:2025npr,Pang:2025lvh,RoyChoudhury:2025dhe,Paliathanasis:2025cuc,Scherer:2025esj,Giare:2024oil,Liu:2025mub,Teixeira:2025czm,Specogna:2025guo,Cheng:2025lod,Herold:2025hkb,Ozulker:2025ehg,Ormondroyd:2025iaf,Silva:2025twg,Ishak:2025cay,Fazzari:2025lzd,Zhang:2025lam,Song:2025bio,Li:2025ops,Lee:2025pzo,Santos:2025wiv,Khoury:2025txd,Li:2025ula,Kessler:2025kju,Smith:2025icl,Li:2025owk,Li:2025dwz,Li:2026hwq,Li:2026xaz,Giare:2024smz,Lemos:2025bgy,You:2025uon,Turner:2026vzp,Ribeiro:2026lyd,Wang:2026wrk,Wang:2025znm,Yang:2025gaz,Wang:2026vqw,Yang:2026qmz,Pan:2025qwy,Yang:2026yaq,Du:2025xes,Pedrotti:2026ncd,Yao:2025twv,Mukherjee:2026lnb,Yang:2026vti,Fortunato:2025qxc,Zhou:2026dti,Kulhkampa:2026bfg,Xu:2026sbw,Zhang:2026axl,Ling:2025lmw,Jiang:2026ngo,Liu:2025myr,Li:2025htp,Li:2025muv,Wu:2025wyk,Wu:2024faw,Ling:2026awm,Bella:2026zuk,Yin:2026gss,Wu:2025vrl,Du:2026cly,Du:2024pai,Jiang:2024viw,DESI:2025ejh,Giare:2025ath,Du:2025iow,Li:2026mbh,Yang:2026qon,Liu:2026xfl,Giare:2026opg,Colgain:2026ryf,Zhou:2026ive,Du:2026ktt,Zhang:2025dwu}; see Refs.~\cite{CosmoVerseNetwork:2025alb,Cai:2025mas,Li:2026asg,Anchordoqui:2026hys,Zhang:2026zbs,Giare:2026oti} for recent reviews.} In the $w_0w_a$CDM model, the upper limit is relaxed to $\sum m_\nu<0.163\,\mathrm{eV}$, illustrating the significant impact of DE evolution on cosmological neutrino mass constraints. Interestingly, \citet{Du:2025xes} obtained $\sum m_\nu=0.098^{+0.016}_{-0.037}\,\mathrm{eV}$ within the $w_0w_a$CDM model with a free effective number of relativistic species $N_{\rm eff}$ by combining DESI DR2, CMB, DESY5 type Ia supernova (SN), and DESY1 weak lensing data, finding a preference for a nonzero neutrino mass at the $2.7\sigma$ level. On the other hand, allowing the effective total neutrino mass $\sum m_{\nu,\mathrm{eff}}$ to take negative values, the DESI Collaboration found that the combination of CMB and DESI DR2 BAO data favors a negative effective neutrino mass in $\Lambda$CDM, leading to a tension of approximately $3\sigma$ with the lower bound for the normal ordering~\cite{Craig:2024tky,Green:2024xbb,Elbers:2024sha,Naredo-Tuero:2024sgf,DESI:2025ejh,Graham:2025dqn}. In the $w_0w_a$CDM model, the preference for a negative effective neutrino mass is substantially weakened, and the inferred effective neutrino mass is consistent with zero.\footnote{Recent studies have explored this effective neutrino mass in various DE models~\cite{Elbers:2024sha,DESI:2025ejh,Pulido-Hernandez:2026hcs,Yang:2026yaq,Wang:2026gvg,Li:2026mbh}. In particular, \citet{Li:2026mbh} found that a coupled quintessence model i nvolving an interaction between dark matter and a scalar field can alleviate the neutrino mass tension, bringing the lower bound for the normal ordering into agreement with cosmological constraints within $2\sigma$, without requiring the scalar-field EoS to cross $w=-1$.} These findings further underscore the importance of DE evolution in the cosmological inference of neutrino masses.

The recently proposed metastable emergent DE (MEDE) model provides a new framework for describing the late-time evolution of DE indicated by the DESI observations~\cite{Li:2026hwq,Liu:2026xfl}. In this model, DE remains subdominant in the early universe, gradually emerges at late times, and eventually decays in the future. The MEDE model extends the phenomenologically emergent DE (PEDE) and generalized emergent DE (GEDE) models~\cite{Li:2019yem,Li:2020ybr}.\footnote{The PEDE model adopts a fixed emergence history of DE, with its EoS satisfying $w<-1$ throughout the observed redshift range, whereas the GEDE model introduces an additional free parameter to characterize different emergence rates of DE.} A key feature of the MEDE model is that the DE EoS can smoothly cross $w=-1$, exhibiting a quintom evolution from $w<-1$ to $w>-1$. Previous studies have shown that the MEDE model provides a fit to current cosmological observations comparable to that of the $w_0w_a$CDM model~\cite{Li:2026hwq}. Therefore, the emergent DE scenario offers a competitive framework for investigating neutrino masses in cosmology.

In this work, we investigate cosmological constraints on the total neutrino mass $\sum m_\nu$ within the emergent DE framework and explore the impact of DE evolution on these constraints. By combining CMB, DESI DR2 BAO, and DES-Dovekie supernova data, we obtain an upper limit of $\sum m_\nu<0.131\,\mathrm{eV}$ in the MEDE model, which is approximately 79\% looser than the corresponding limit of $0.073\,\mathrm{eV}$ in $\Lambda$CDM and comparable to that of $0.128\,\mathrm{eV}$ in $w_0w_a$CDM. Interestingly, the PEDE model yields $\sum m_\nu=0.142\pm0.047\,\mathrm{eV}$, with the central value lying approximately $3\sigma$ above zero. This preference for a nonzero neutrino mass is associated with the pronounced phantom behavior ($w<-1$) of DE in the PEDE model, further highlighting the impact of DE evolution on cosmological neutrino mass constraints.

The paper is organized as follows. Section~\ref{sec2} describes our models and datasets. Section~\ref{sec3} presents the results and discussions. Section~\ref{sec4} summarizes the main conclusions.

\section{Methodology and data}\label{sec2}

\subsection{Emergent DE models}\label{sec2.1}

In a spatially flat Friedmann-Lema\^itre-Robertson-Walker universe, the Friedmann equation is given by
\begin{equation}
\begin{aligned}
H^2(z) = H_0^2\Bigl[(&\Omega_{\rm b}+\Omega_{\rm c})(1+z)^3 \\
       &+\Omega_{\rm r}(1+z)^4
         +\Omega_\nu(z)+\Omega_{\rm de}(z)\Bigr],
\end{aligned}
\end{equation}
where $H(z)$ is the Hubble parameter, $H_0$ is the Hubble constant, and $\Omega_{\rm b}$, $\Omega_{\rm c}$, and $\Omega_{\rm r}$ denote the present-day density parameters of baryons, cold dark matter, and radiation (excluding massive neutrinos), respectively. Here, $\Omega_\nu(z)$ and $\Omega_{\rm de}(z)$ are the energy densities of massive neutrinos and DE at redshift $z$ in units of the present-day critical density $\rho_{\rm crit}=3H_0^2/(8\pi G)$, with $G$ being Newton's gravitational constant. The evolution of $\Omega_{\rm de}(z)$ is given by
\begin{equation}
    \Omega_{\rm de}(z)=\Omega_{\rm de}\exp\left[3\int_0^z\frac{1+w(z')}{1+z'}{\rm d}z'\right],
    \label{eq:de_evolution}
\end{equation}
where $w(z)\equiv p_{\rm de}(z)/\rho_{\rm de}(z)$ is the DE equation of state (EoS), with $p_{\rm de}(z)$ and $\rho_{\rm de}(z)$ being its pressure and energy density, respectively, and $\Omega_{\rm de}=1-\Omega_{\rm m}-\Omega_{\rm r}$ is the present-day DE density parameter. Here, $\Omega_{\rm m}=\Omega_{\rm b}+\Omega_{\rm c}+\Omega_\nu(0)$ is the present-day total matter density parameter.

In the PEDE model~\cite{Li:2019yem}, the EoS of DE is given by
\begin{equation}
    w(z)=-1-\frac{1}{3\ln 10}\left[1+\tanh\left(\log_{10}(1+z)\right)\right],
    \label{eq:pede_w}
\end{equation}
and the corresponding DE density evolves as
\begin{equation}
    \Omega_{\rm de}(z)=\Omega_{\rm de}\left[1-\tanh\left(\log_{10}(1+z)\right)\right].
    \label{eq:pede_omega}
\end{equation}
The PEDE model features a fixed phantom EoS ($w<-1$) throughout the cosmic evolution at finite redshifts and has the same number of free cosmological parameters as the $\Lambda$CDM model.

The GEDE model~\cite{Li:2020ybr,Yang:2021eud} extends the PEDE scenario by introducing a free parameter $\Delta$ to characterize the emergence rate of DE. Its EoS is parameterized as
\begin{equation}
    w(z)=-1-\frac{\Delta}{3\ln 10}\left[1+\tanh\left(\Delta\log_{10}\frac{1+z}{1+z_{\rm t}}\right)\right],
    \label{eq:gede_w}
\end{equation}
and the corresponding DE density evolves as
\begin{equation}
    \Omega_{\rm de}(z)=\Omega_{\rm de}\frac{1-\tanh\left[\Delta\log_{10}\left(\frac{1+z}{1+z_{\rm t}}\right)\right]}{1+\tanh\left[\Delta\log_{10}(1+z_{\rm t})\right]},
    \label{eq:gede_omega}
\end{equation}
where $z_{\rm t}$ is the transition redshift, determined by the matter--DE equality condition $\Omega_{\rm de}(z_{\rm t})=\Omega_{\rm m}(1+z_{\rm t})^3$ adopted in the GEDE model. The parameter $\Delta$ determines the evolutionary behavior of DE, with $\Delta>0$ and $\Delta<0$ corresponding to the phantom and quintessence regimes, respectively, while $\Delta=0$ recovers the $\Lambda$CDM model.

The MEDE model~\cite{Li:2026hwq} further extends the emergent DE framework by introducing a metastable evolution of DE, with its EoS parameterized as
\begin{equation}
    w(z)=-1-\Delta\tanh\left[\log_{10}\left(\frac{1+z}{1+z_{\rm t}}\right)\right],
    \label{eq:mede_w}
\end{equation}
and the corresponding DE density evolves as
\begin{equation}
    \Omega_{\rm de}(z)=\Omega_{\rm de}\left[\frac{\cosh\left(\log_{10}\frac{1+z}{1+z_{\rm t}}\right)}{\cosh\left(\log_{10}\frac{1}{1+z_{\rm t}}\right)}\right]^{-3\Delta\ln 10}.
    \label{eq:mede_rho}
\end{equation}
In the MEDE model, both $\Delta$ and $z_{\rm t}$ are free parameters, characterizing the amplitude of the EoS evolution and the redshift at which $w$ crosses $-1$, respectively. For $\Delta>0$, DE evolves from $w<-1$ at $z>z_{\rm t}$ to $w>-1$ at $z<z_{\rm t}$, exhibiting a quintom evolution. For $\Delta=0$, the MEDE model reduces to the $\Lambda$CDM model.

For comparison, we also consider the $\Lambda$CDM and $w_0w_a$CDM models, with EoS parameterized as~\cite{Chevallier:2000qy,Linder:2002et}
\begin{equation}
    w(z)=w_0+w_a\frac{z}{1+z},
    \label{eq:cpl_w}
\end{equation}
where $w_0$ is the present-day value of the DE EoS and $w_a$ characterizes its time evolution.

Within each of these five cosmological models, we vary the total mass of the three active neutrinos, $\sum m_\nu=m_1+m_2+m_3$, where $m_i$ ($i=1,2,3$) denotes the mass of the $i$th neutrino mass eigenstate. Throughout this work, the suffix $+\sum m_\nu$ denotes the corresponding model with a free total neutrino mass.

\subsection{Cosmological data}
\label{sec2.3}
We implement the emergent dark-energy models in a modified version of the Boltzmann code \texttt{CAMB}~\cite{Lewis:1999bs,Li:2023fdk}. We perform parameter estimation using Markov chain Monte Carlo (MCMC) sampling with \texttt{Cobaya}~\cite{Torrado:2020dgo}. We evolve linear dark-energy perturbations using the extended parametrized post-Friedmann method~\cite{Hu:2007gi,Fang:2008sv,Li:2014eha}. The flat prior ranges adopted for all sampled parameters are summarized in Table~\ref{tab:priors_models}. We assess chain convergence using the Gelman--Rubin statistic and require $R-1<0.02$~\cite{Gelman:1992zz}. The posterior distributions are analyzed with \texttt{GetDist}~\cite{Lewis:2019xzd}. To compare the statistical performance of different cosmological models, we consider the difference in $\chi^2$ evaluated at the maximum a posteriori (MAP) point, $\Delta\chi^2_{\rm MAP}$, and the difference in the deviance information criterion (DIC)~\cite{Liddle:2007fy,Spiegelhalter:2002yvw}. The DIC is defined as
\begin{equation}
    {\rm DIC}=\chi^2(\bar{\boldsymbol{\theta}})+2p_D,\qquad p_D=\overline{\chi^2(\boldsymbol{\theta})}-\chi^2(\bar{\boldsymbol{\theta}}),
\end{equation}
where $\boldsymbol{\theta}$ denotes the model parameter vector, the overbar denotes the posterior mean, and $p_D$ is the effective number of model parameters. Both $\Delta\chi^2_{\rm MAP}$ and $\Delta{\rm DIC}$ are defined relative to the $\Lambda{\rm CDM}+\sum m_\nu$ model. Negative values of $\Delta\chi^2_{\rm MAP}$ indicate an improvement in the fit to the observational data, while negative values of $\Delta{\rm DIC}$ indicate a statistical preference for the extended model.

\begin{table}[t]
\centering
\renewcommand{\arraystretch}{1.2}
\caption{Flat priors on the sampled cosmological parameters.}
\label{tab:priors_models}
\begingroup
\small
\setlength{\extrarowheight}{0.5ex} 
\renewcommand{\arraystretch}{1.25} 
\begin{tabular*}{\linewidth}{@{\hspace{0.4cm}} @{\extracolsep{\fill}} c c c @{\hspace{0.4cm}}}
\hline\hline
\textbf{Model} & \textbf{Parameter} & \textbf{Prior} \\
\hline
\multirow{6}{*}{\textbf{$\Lambda$CDM / PEDE}} 
  & $\Omega_{\mathrm{b}} h^2$ & $\mathcal{U}[0.005, 0.1]$ \\
  & $\Omega_{\mathrm{c}} h^2$ & $\mathcal{U}[0.001, 0.99]$ \\
  & $100\theta_{\mathrm{MC}}$ & $\mathcal{U}[0.5, 10]$ \\
  & $\tau_{\mathrm{reio}}$ & $\mathcal{U}[0.01, 0.8]$ \\
  & $\ln (10^{10}A_{\mathrm{s}})$ & $\mathcal{U}[1.61, 3.91]$ \\
  & $n_{\mathrm{s}}$ & $\mathcal{U}[0.8, 1.2]$ \\
\hline
\raisebox{-0.4ex}{\textbf{GEDE}} & $\Delta$ & $\mathcal{U}[-2, 3]$ \\
\hline
\multirow{2}{*}{\raisebox{-0.4ex}{\textbf{MEDE}}} 
  & $\Delta$ & $\mathcal{U}[-2, 3]$ \\
  & $z_{\mathrm{t}}$ & $\mathcal{U}[0, 2]$ \\
\hline
\multirow{2}{*}{\raisebox{-0.4ex}{\textbf{$w_0w_a$CDM}}} 
  & $w_0$ & $\mathcal{U}[-3, 1]$ \\
  & $w_a$ & $\mathcal{U}[-3, 2]$ \\
\hline
\textbf{Neutrino mass} & $\sum m_\nu~[\mathrm{eV}]$ & $\mathcal{U}[0, 5]$ \\
\hline\hline
\end{tabular*}
\endgroup
\end{table}

\begin{table*}[!htbp]
\centering
\caption{Cosmological parameter constraints for $\Lambda$CDM$+\sum m_\nu$, PEDE$+\sum m_\nu$, GEDE$+\sum m_\nu$, MEDE$+\sum m_\nu$ and $w_0w_a$CDM$+\sum m_\nu$ from CMB+DESI and its combinations with PantheonPlus, Union3, and DES-Dovekie. Uncertainties are given at $68\%$ CL, while upper limits on $\sum m_\nu$ are given at $95\%$ CL. Here, $H_0$ is in ${\rm km}\,{\rm s}^{-1}\,{\rm Mpc}^{-1}$ and $\sum m_\nu$ is in ${\rm eV}$.}
\label{tab2}
\setlength{\tabcolsep}{1.3mm}
\renewcommand{\arraystretch}{1.4}
\footnotesize
\makeatletter
\fontsize{\dimexpr \f@size pt * 95 / 100 \relax}{\dimexpr \f@size pt * 116 / 100 \relax}\selectfont
\makeatother
\begin{tabular}{lccccccc}
\hline\hline
\textbf{Model / Dataset} & $H_0$ & $\Omega_{\rm m}$ & $\sum m_\nu$ & $\Delta$ & $z_{\rm t}$ & $w_0$ & $w_a$ \\
\hline
\multicolumn{8}{l}{\textbf{$\Lambda$CDM+$\sum m_\nu$}} \\
CMB+DESI & $68.35\pm0.29$ & $0.3011\pm0.0037$ & $<0.065$ & $-$ & $-$ & $-$ & $-$ \\
CMB+DESI+PantheonPlus & $68.28^{+0.31}_{-0.28}$ & $0.3019^{+0.0034}_{-0.0040}$ & $<0.066$ & $-$ & $-$ & $-$ & $-$ \\
CMB+DESI+Union3 & $68.26\pm0.29$ & $0.3021^{+0.0034}_{-0.0038}$ & $<0.070$ & $-$ & $-$ & $-$ & $-$ \\
CMB+DESI+DES-Dovekie & $68.22\pm0.30$ & $0.3027\pm0.0037$ & $<0.073$ & $-$ & $-$ & $-$ & $-$ \\
\hline
\multicolumn{8}{l}{\textbf{PEDE+$\sum m_\nu$}} \\
CMB+DESI & $71.97\pm0.38$ & $0.2759\pm0.0038$ & $0.081^{+0.040}_{-0.054}$ & $-$ & $-$ & $-$ & $-$ \\
CMB+DESI+PantheonPlus & $71.23\pm0.40$ & $0.2835\pm0.0040$ & $0.126\pm0.049$ & $-$ & $-$ & $-$ & $-$ \\
CMB+DESI+Union3 & $71.55\pm0.41$ & $0.2802\pm0.0041$ & $0.106\pm0.048$ & $-$ & $-$ & $-$ & $-$ \\
CMB+DESI+DES-Dovekie & $71.01\pm0.41$ & $0.2857\pm0.0041$ & $0.142\pm0.047$ & $-$ & $-$ & $-$ & $-$ \\
\hline
\multicolumn{8}{l}{\textbf{GEDE+$\sum m_\nu$}} \\
CMB+DESI & $69.28\pm0.91$ & $0.2941\pm0.0072$ & $<0.090$ & $0.26^{+0.25}_{-0.23}$ & $-$ & $-$ & $-$ \\
CMB+DESI+PantheonPlus & $67.91\pm0.58$ & $0.3046\pm0.0051$ & $<0.059$ & $-0.12^{+0.18}_{-0.16}$ & $-$ & $-$ & $-$ \\
CMB+DESI+Union3 & $67.84\pm0.76$ & $0.3053\pm0.0064$ & $<0.069$ & $-0.14^{+0.24}_{-0.20}$ & $-$ & $-$ & $-$ \\
CMB+DESI+DES-Dovekie & $67.73\pm0.56$ & $0.3062\pm0.0050$ & $<0.065$ & $-0.17\pm0.17$ & $-$ & $-$ & $-$ \\
\hline
\multicolumn{8}{l}{\textbf{MEDE+$\sum m_\nu$}} \\
CMB+DESI & $64.90\pm1.90$ & $0.3400^{+0.0170}_{-0.0240}$ & $<0.158$ & $0.99^{+0.35}_{-0.55}$ & $0.521\pm0.095$ & $-$ & $-$ \\
CMB+DESI+PantheonPlus & $67.61\pm0.60$ & $0.3100\pm0.0059$ & $<0.114$ & $0.36^{+0.14}_{-0.19}$ & $0.440^{+0.110}_{-0.150}$ & $-$ & $-$ \\
CMB+DESI+Union3 & $66.22\pm0.82$ & $0.3242\pm0.0087$ & $<0.138$ & $1.47^{+0.46}_{-0.56}$ & $0.513^{+0.066}_{-0.110}$ & $-$ & $-$ \\
CMB+DESI+DES-Dovekie & $67.45\pm0.55$ & $0.3120\pm0.0055$ & $<0.131$ & $0.99^{+0.32}_{-0.43}$ & $0.437^{+0.069}_{-0.120}$ & $-$ & $-$ \\
\hline
\multicolumn{8}{l}{\textbf{$w_0w_a$CDM+$\sum m_\nu$}} \\
CMB+DESI & $63.66^{+1.67}_{-2.16}$ & $0.3527\pm0.0225$ & $<0.163$ & $-$ & $-$ & $-0.42^{+0.24}_{-0.21}$ & $-1.75^{+0.66}_{-0.69}$ \\
CMB+DESI+PantheonPlus & $67.54^{+0.58}_{-0.57}$ & $0.3109^{+0.0056}_{-0.0057}$ & $<0.117$ & $-$ & $-$ & $-0.84\pm0.05$ & $-0.57^{+0.23}_{-0.19}$ \\
CMB+DESI+Union3 & $65.96\pm0.83$ & $0.3269\pm0.0087$ & $<0.139$ & $-$ & $-$ & $-0.67\pm0.09$ & $-1.06^{+0.34}_{-0.28}$ \\
CMB+DESI+DES-Dovekie & $67.34^{+0.55}_{-0.56}$ & $0.3132\pm0.0055$ & $<0.128$ & $-$ & $-$ & $-0.81\pm0.06$ & $-0.71^{+0.25}_{-0.20}$ \\
\hline\hline
\end{tabular}
\end{table*}

\begin{itemize}
\item \textbf{CMB:} We use the Planck 2018 Commander TT and SimAll EE likelihoods at low multipoles ($2\leq\ell\leq30$), together with the Planck PR4 CamSpec likelihood for the high-$\ell$ TT, TE, and EE power spectra ($\ell>30$)~\cite{Planck:2018vyg,Efstathiou:2019mdh,Planck:2019nip,Rosenberg:2022sdy}. We also include the combined Planck PR4 and ACT DR6 CMB lensing likelihood~\cite{ACT:2023dou}.
\item \textbf{DESI:} The BAO measurements obtained from DESI DR2 using galaxies, quasars, and the Lyman-$\alpha$ forest are summarized in Table IV of Ref.~\cite{DESI:2025zgx}. 
\item \textbf{PantheonPlus:} The PantheonPlus dataset contains 1701 light curves corresponding to 1550 Type Ia supernovae (SNe) from 18 surveys, covering \(0.01<z<2.26\), with improved calibration and systematic treatments~\cite{Brout:2022vxf}.
\item \textbf{DES-Dovekie:} The DES-Dovekie dataset is a recalibrated and reanalyzed SN sample based on the DESY5 sample and the Dovekie cross-calibration program, and contains approximately 1800 supernovae~\cite{DES:2025sig}.
\item \textbf{Union3:} The Union3 sample includes more than 2087 SNe from multiple surveys, homogenized for photometric calibration and light-curve fitting over \(0.01<z<2.3\)~\cite{Rubin:2023jdq}.
\end{itemize}

\begin{figure*}[!t]
\centering
\includegraphics[width=0.95\textwidth]{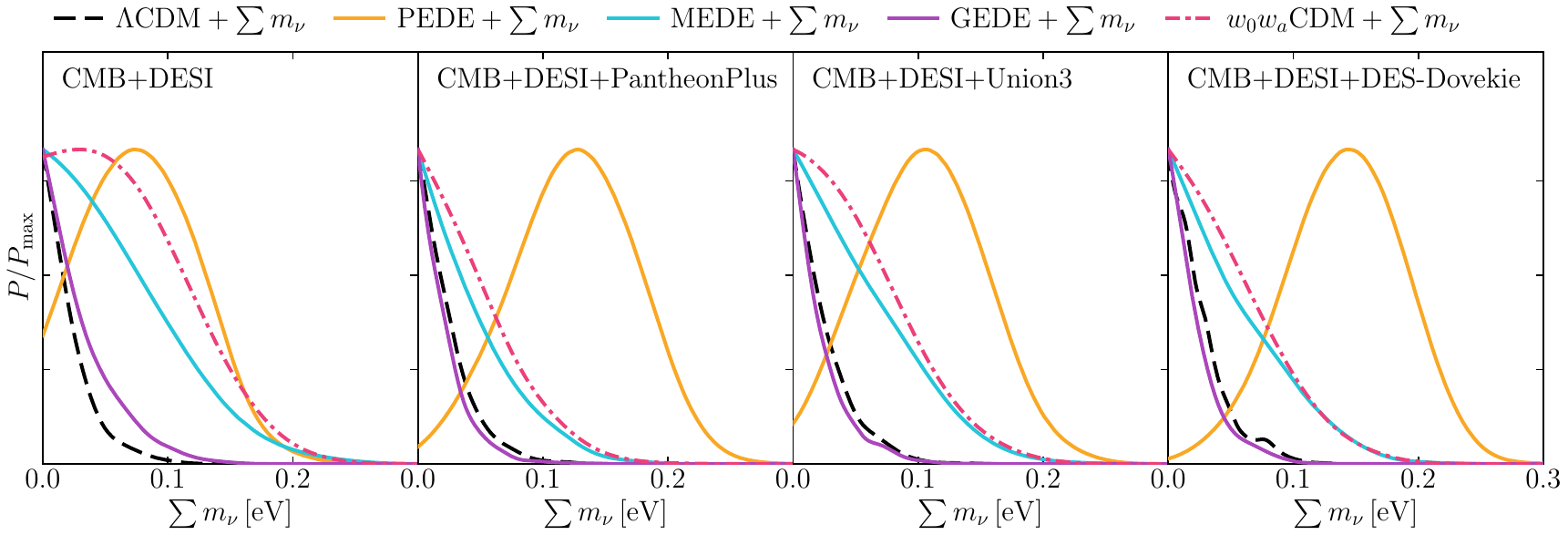}
\caption{\label{fig1}
One-dimensional marginalized posterior distributions of the total neutrino mass $\sum m_\nu$ for the considered models, obtained from the CMB+DESI, CMB+DESI+PantheonPlus, CMB+DESI+Union3 and CMB+DESI+DES-Dovekie data.}
\end{figure*}

\section{Results and discussion}\label{sec3}

\begin{figure*}[!t]
\centering
\includegraphics[width=\textwidth]{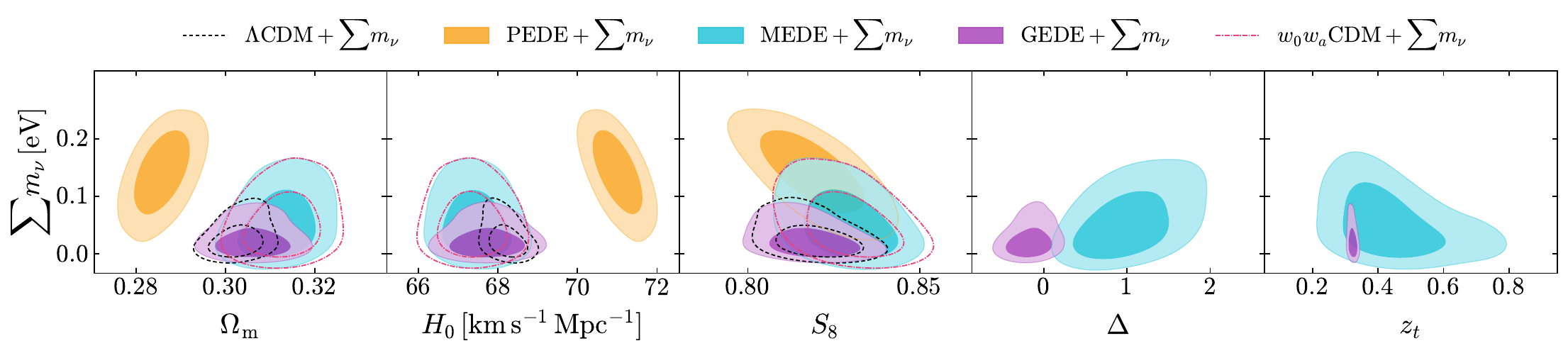}
\caption{\label{fig2} Two-dimensional marginalized contours at $68\%$ and $95\%$ CL between $\sum m_\nu$ and the cosmological parameters $\Omega_{\rm m}$, $H_0$, $S_8$, $\Delta$, and $z_{\rm t}$ for these models, using the CMB+DESI+DES-Dovekie data.
}
\end{figure*}

\begin{figure}[!t]
\centering
\includegraphics[width=0.46\textwidth]{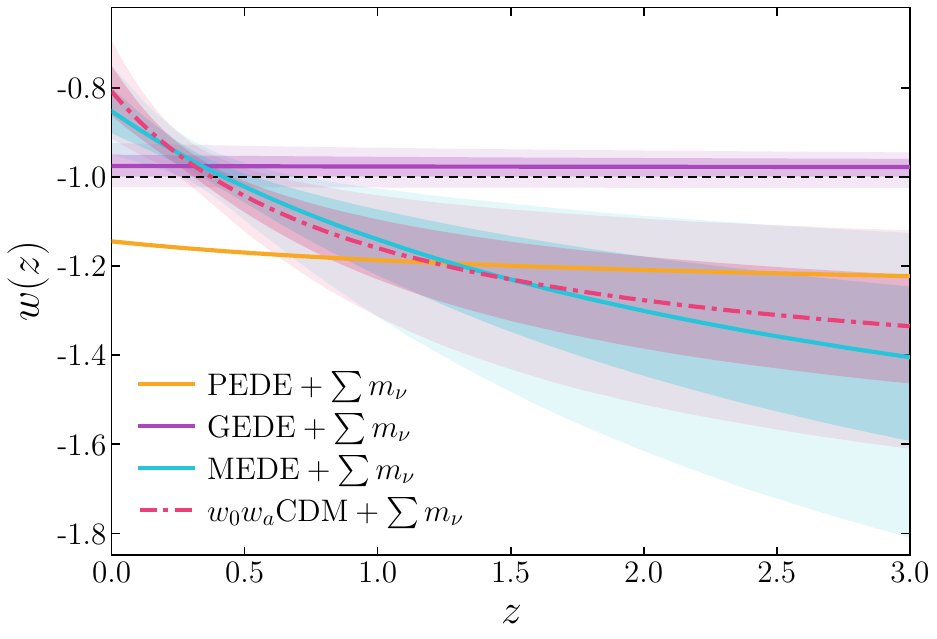}
\caption{Reconstructed redshift evolution of the DE EoS $w(z)$ for the considered models, obtained from the CMB+DESI+DES-Dovekie data. The orange solid curve is the fixed PEDE prediction. Purple and cyan solid curves and the pink dash-dotted curve show the posterior medians for GEDE, MEDE, and $w_0w_a$CDM, respectively. The darker and lighter bands indicate the pointwise $68\%$ and $95\%$ credible intervals. The horizontal dashed line marks $w=-1$.}
\label{fig3}
\end{figure}

The cosmological parameter constraints obtained in this section are summarized in Table~\ref{tab2}. Figure~\ref{fig1} shows the one-dimensional marginalized posterior distributions of $\sum m_\nu$, Fig.~\ref{fig2} shows its two-dimensional correlations with the main cosmological and DE parameters, and Fig.~\ref{fig3} shows the reconstructed evolution of the DE EoS. Finally, Table~\ref{tab3} lists the values of $\Delta\chi^2_{\rm MAP}$ and $\Delta{\rm DIC}$ for the emergent DE models relative to the $\Lambda{\rm CDM}+\sum m_\nu$ model.

As shown in Table~\ref{tab2} and Fig.~\ref{fig1}, in the $\Lambda$CDM model, the inclusion of the DES-Dovekie data slightly relaxes the upper limit on the total neutrino mass from $0.065\,\mathrm{eV}$ obtained with CMB+DESI to $0.073\,\mathrm{eV}$. In contrast, both the MEDE and $w_0w_a$CDM models substantially relax the neutrino mass constraints. For example, for the CMB+DESI+DES-Dovekie data, the MEDE and $w_0w_a$CDM models yield $\sum m_\nu<0.131\,\mathrm{eV}$ and $0.128\,\mathrm{eV}$, respectively, relaxing the corresponding limit in the $\Lambda$CDM model by approximately 79\% and 75\%. Similar results are obtained with the other SN datasets. The close agreement between the neutrino mass constraints in the MEDE and $w_0w_a$CDM models can be understood from their similar DE EoS evolution. In the MEDE model, the CMB+DESI+DES-Dovekie data give $\Delta=0.99^{+0.32}_{-0.43}$ and $z_{\rm t}=0.437^{+0.069}_{-0.120}$. As can be seen from Fig.~\ref{fig2}, $\sum m_\nu$ is positively correlated with $\Delta$ and negatively correlated with $z_{\rm t}$, indicating that a larger amplitude of the EoS evolution and a later crossing of $w=-1$ allow for larger neutrino masses. According to Eq.~(\ref{eq:mede_w}), these two parameters jointly characterize the quintom evolution of DE from $w<-1$ at early times to $w>-1$ at late times. As shown in Fig.~\ref{fig3}, the evolution of the DE EoS in the MEDE model closely resembles that in the $w_0w_a$CDM model over the redshift range probed by the observations. The similar DE evolution histories and the associated geometrical degeneracies with the neutrino mass explain why the two models yield nearly identical neutrino mass constraints.

Interestingly, in the PEDE model, all data combinations show a preference for a nonzero neutrino mass. Meanwhile, the PEDE model also yields higher values of $H_0$ than the other models. For example, for the CMB+DESI+DES-Dovekie data, we obtain $\sum m_\nu=0.142\pm0.047\,\mathrm{eV}$ and $H_0=71.01\pm0.41\,\mathrm{km\,s^{-1}\,Mpc^{-1}}$, indicating a preference for a nonzero neutrino mass at approximately the $3.0\sigma$ level and substantially alleviating the Hubble tension. These results can be understood from the phantom behavior of DE in the PEDE model. As shown in Fig.~\ref{fig3}, the DE EoS in the PEDE model always satisfies $w<-1$, leading to a lower DE density in the past than that of a cosmological constant for the same present-day DE density. Larger neutrino masses increase the matter density in the late universe, compensating for the effect of DE evolution on the cosmic expansion history. Meanwhile, the phantom behavior of DE drives stronger late-time cosmic acceleration and favors a higher value of $H_0$ under the CMB acoustic-scale constraint. In addition, for the GEDE model, adding the DES-Dovekie data tightens the upper limit on $\sum m_\nu$ from $0.090\,\mathrm{eV}$ to $0.065\,\mathrm{eV}$. This is because SN distance measurements favor a higher $\Omega_{\rm m}$ and a smaller $\Delta$, both of which reduce the dimensionless luminosity distance. Consequently, the constraint on $\Delta$ shifts from $0.26^{+0.25}_{-0.23}$ to $-0.17\pm0.17$, and the resulting quintessence-like behavior ($w>-1$) leads to tighter neutrino mass constraints owing to the positive correlation between $\Delta$ and $\sum m_\nu$.

\begin{table}[!htbp]
\centering
\caption{Summary of goodness-of-fit and model comparison metrics for the $\mathrm{PEDE}+\sum m_\nu$, $\mathrm{GEDE}+\sum m_\nu$, and $\mathrm{MEDE}+\sum m_\nu$ models relative to $\Lambda\mathrm{CDM}+\sum m_\nu$. For each data combination, we report the $\Delta\chi^2_{\rm MAP}$ contributions from CMB, BAO, and SN, the total $\Delta\chi^2_{\rm MAP}$, and the $\Delta{\rm DIC}$. Negative values indicate an improvement with respect to $\Lambda\mathrm{CDM}+\sum m_\nu$.}
\label{tab3}
\footnotesize
\setlength{\tabcolsep}{3.5pt}
\renewcommand{\arraystretch}{1.15}
\begin{tabular}{l|cccc|c}
\hline\hline
 & \multicolumn{4}{c|}{$\Delta\chi^2_{\rm MAP}$} & \\
Model/Data & CMB & BAO & SN & Total & $\Delta{\rm DIC}$ \\
\hline
\multicolumn{6}{l}{\textbf{PEDE}$\boldsymbol{+\sum m_\nu}$} \\
\texttt{\textbf{CMB+DESI}}                  & $-1.50$ & $14.38$ & --                  & $12.88$ & $9.06$  \\
\texttt{\textbf{CMB+DESI+PantheonPlus}}     & $-0.75$ & $15.05$ & $38.14$ & $52.44$ & $48.66$ \\
\texttt{\textbf{CMB+DESI+DES-Dovekie}}     & $-2.37$ & $16.23$ & $48.10$ & $61.96$ & $61.55$ \\
\texttt{\textbf{CMB+DESI+Union3}}           & $-1.24$ & $13.16$ & $24.66$ & $36.58$ & $34.61$ \\
\hline
\multicolumn{6}{l}{\textbf{GEDE}$\boldsymbol{+\sum m_\nu}$} \\
\texttt{\textbf{CMB+DESI}}                  & $0.06$ & $-0.15$           & --      & $-0.09$           & $1.03$ \\
\texttt{\textbf{CMB+DESI+PantheonPlus}}     & $2.99$ & $-0.92$           & $-2.03$ & $0.04$ & $0.46$ \\
\texttt{\textbf{CMB+DESI+DES-Dovekie}}     & $1.30$ & $0.62$ & $-3.46$ & $-1.54$           & $0.90$ \\
\texttt{\textbf{CMB+DESI+Union3}}           & $0.11$ & $0.40$ & $-1.79$ & $-1.28$           & $2.25$ \\
\hline
\multicolumn{6}{l}{\textbf{MEDE}$\boldsymbol{+\sum m_\nu}$} \\
\texttt{\textbf{CMB+DESI}}                  & $-1.64$ & $-3.88$ & --      & $-5.52$  & $-5.73$  \\
\texttt{\textbf{CMB+DESI+PantheonPlus}}     & $-0.18$ & $-2.71$ & $-3.26$ & $-6.15$  & $-4.36$  \\
\texttt{\textbf{CMB+DESI+DES-Dovekie}}     & $-2.58$ & $-1.69$ & $-5.84$ & $-10.11$ & $-8.82$  \\
\texttt{\textbf{CMB+DESI+Union3}}           & $-2.20$ & $-4.10$ & $-6.40$ & $-12.70$ & $-10.15$ \\
\hline\hline
\end{tabular}
\end{table}

Table~\ref{tab3} presents the values of $\Delta\chi^2_{\rm MAP}$ and $\Delta{\rm DIC}$ for the three emergent DE models relative to the $\Lambda{\rm CDM}+\sum m_\nu$ model, where we also report the individual contributions to $\Delta\chi^2_{\rm MAP}$ from CMB, BAO, and SN. The MEDE model is statistically favored over the $\Lambda$CDM model for all data combinations. For example, for the CMB+DESI+DES-Dovekie data, the MEDE model yields $\Delta\chi^2_{\rm MAP}=-10.11$ and $\Delta{\rm DIC}=-8.82$, with improved fits to all three datasets (CMB, BAO, and SN). This is mainly because the MEDE model can accommodate the quintom evolution of DE from $w<-1$ to $w>-1$ favored by current late-time cosmological observations. In contrast, although the PEDE model favors a nonzero neutrino mass and yields a higher value of $H_0$, its fixed phantom evolution is strongly disfavored by late-time cosmological observations. For the same data combination, the contributions to $\Delta\chi^2_{\rm MAP}$ from BAO and SN are $16.23$ and $48.10$, respectively. For the GEDE model, current cosmological observations favor a DE EoS close to that of a cosmological constant, resulting in a fitting performance similar to that of the $\Lambda$CDM model.

\section{Conclusion}\label{sec4}

In this work, we investigate cosmological neutrino mass constraints in three emergent DE models, i.e., PEDE, GEDE, and MEDE, and explore how different DE evolution histories affect the inference of neutrino masses. We utilize CMB, DESI DR2 BAO, and PantheonPlus, Union3, and DES-Dovekie SN data in our analysis.

We find that the MEDE and $w_0w_a$CDM models exhibit similar DE EoS evolution, both substantially relaxing the neutrino mass constraints. For the CMB+DESI+DES-Dovekie data, the MEDE model yields $\sum m_\nu<0.131\,\mathrm{eV}$, relaxing the corresponding upper limit in the $\Lambda$CDM model by approximately 79\%. This is mainly because the MEDE model accommodates the quintom evolution of DE from $w<-1$ to $w>-1$ favored by current late-time cosmological observations. Meanwhile, the MEDE model is statistically favored over the $\Lambda$CDM model for all data combinations. For example, the CMB+DESI+DES-Dovekie data give $\Delta\chi^2_{\rm MAP}=-10.11$ and $\Delta{\rm DIC}=-8.82$. Interestingly, the PEDE model not only favors a nonzero neutrino mass but also alleviates the Hubble tension. For the CMB+DESI+DES-Dovekie data, we obtain $\sum m_\nu=0.142\pm0.047\,\mathrm{eV}$, corresponding to a preference for a nonzero neutrino mass at approximately the $3.0\sigma$ level. However, the persistent phantom behavior predicted by the PEDE model differs substantially from the DE evolution favored by current BAO and SN data, making this model strongly disfavored by late-time cosmological observations. This indicates that, in the PEDE model, the preference for a nonzero neutrino mass and the alleviation of the Hubble tension come at the cost of a substantially worse fit to current cosmological observations.

Our study further highlights the important impact of DE evolution on the cosmological inference of neutrino masses and demonstrates that the MEDE model provides a competitive framework for investigating DE and neutrino masses. In the future, large-scale galaxy surveys such as DESI, Euclid~\cite{Euclid:2024yrr}, LSST~\cite{LSST:2008ijt}, and CSST~\cite{Gong:2019yxt} will provide increasingly precise measurements of the cosmic expansion history and structure growth through BAO, redshift-space distortions, weak gravitational lensing, and CMB lensing. Combining geometrical and structure growth information will help break the parameter degeneracies between DE and neutrino masses, further test the emergence and metastable evolution of DE, and provide valuable cosmological information for determining neutrino masses.

\section*{Acknowledgments}
We thank Sheng-Han Zhou, Zhao-Yu Li, Hui Li, and Yun-He Li for helpful discussions. This work was supported by the National Natural Science Foundation of China (Grants Nos. 12533001, 12575049, and 12473001), the National SKA Program of China (Grants Nos. 2022SKA0110200 and 2022SKA0110203), the China Manned Space Program (Grant No. CMS-CSST-2025-A02), and the 111 Project (Grant No. B16009). T.H. is supported by the National Natural Science Foundation of China (Grant No. 12675061). X.L. is supported by the Natural Science Foundation of Hebei Province under Grant No.~A2026205012 and the National Natural Science Foundation of China (No. 12673002). OpenAI's ChatGPT and Codex (GPT-6.2 Astra) were used to improve the language of the manuscript, cross-check algebraic calculations and derivations, and assist with code modification and numerical checks. The authors take full responsibility for the scientific content and conclusions of this work. 

\bibliography{main}

\end{document}